\documentclass[11pt]{article}

\title{Tiling the Plane by a Single Disconnected Polyomino is Undecidable}%
\author{%
  Erik D. Demaine%
\footnote{\protect\label{footnote:MIT-CSAIL}%
    Computer Science and Artificial Intelligence Laboratory,
    Massachusetts Institute of Technology, Cambridge, MA, USA,
    \protect\href{mailto:edemaine@mit.edu}{\protect\nolinkurl{edemaine@mit.edu}}}
  \and
  Stefan Langerman%
\footnote{\protect\label{footnote:ULB}%
    Computer Science Department, Universit\'e libre de Bruxelles, Belgium,
    \protect\href{mailto:stefan.langerman@ulb.be}{\protect\nolinkurl{stefan.langerman@ulb.be}}. S. Langerman is Directeur de Recherche du F.R.S.-FNRS.}
}%

\date{}

  \usepackage[T1]{fontenc}
  \usepackage{libertine}
  \usepackage[margin=1in]{geometry}
  \usepackage{amsmath}
  \usepackage{amssymb}
  \usepackage{amsthm}
  \usepackage{mathtools}
  \usepackage[libertine]{newtxmath}
  \usepackage[scaled=0.96]{zi4}
  \usepackage{upquote}
  \usepackage{mathrsfs}
  \usepackage{microtype}
  \usepackage{enumitem}
  \usepackage{booktabs}
  \usepackage{tabularx}
  \usepackage{graphicx}
  \usepackage{subcaption}
  \usepackage[table]{xcolor}
  \usepackage{tikz}
  \usepackage{tcolorbox}
  \usepackage{leanquote}
  \usepackage{aliascnt}
  \usepackage{xurl}
  \usepackage[numbers,sort&compress]{natbib}
  \usepackage{hyperref}
  \usepackage[capitalise,nameinlink,noabbrev]{cleveref}
\usetikzlibrary{arrows.meta,positioning,calc}
\definecolor{docblue}{RGB}{41,110,166}
\definecolor{figpurple}{RGB}{132,64,174}
\definecolor{figorange}{RGB}{217,107,38}
\definecolor{figgreen}{RGB}{38,128,89}
\definecolor{figpink}{RGB}{222,64,117}
\tikzset{%
  pics/test cells/.style={code={%
    \foreach \angle/\col in {0/figpurple,90/figgreen,180/{figorange!55!yellow},270/figpink} {
      \begin{scope}[rotate=\angle]
        \foreach \x in {-1,1} {
          \fill[\col!78] (\x+0.035,-0.965) rectangle (\x+0.965,-0.035);
        }
      \end{scope}
    }
  }},
  pics/test outline/.default=none,
  pics/test outline/.style={code={%
    \draw[black!90,semithick,line join=round,fill=#1]
      (-1,-1) -- (-1,0) -- (-2,0) -- (-2,1) -- (0,1) -- (0,2)
      -- (1,2) -- (1,0) -- (2,0) -- (2,-1) -- (0,-1) -- (0,-2)
      -- (-1,-2) -- cycle;
  }},
  pics/test arrows/.style={code={%
    \foreach \angle in {0,90,180,270} {
      \begin{scope}[rotate=\angle]
        \draw[-{Latex[length=3pt,width=3pt]},semithick,preaction={draw=white,line width=1.6pt}]
          (-0.5,-0.5) -- (1.55,-0.5);
      \end{scope}
    }
    \foreach \x/\y in {-0.5/-0.5,0.5/-0.5,0.5/0.5,-0.5/0.5} {
      \draw[fill=black,draw=white,thin] (\x,\y) circle (1.55pt);
    }
  }}}
\definecolor{bgblue}{HTML}{C1C1F6}
\definecolor{bgred}{HTML}{F6C1C1}
\definecolor{bgyellow}{HTML}{FFF5C4}
\definecolor{bggreen}{HTML}{CDEECF}
\hypersetup{colorlinks=true,allcolors=docblue!80!black}
\newtheorem{theorem}{Theorem}[section]
\newaliascnt{lemma}{theorem}
\newtheorem{lemma}[lemma]{Lemma}
\aliascntresetthe{lemma}
\newaliascnt{proposition}{theorem}

\aliascntresetthe{proposition}
\newaliascnt{corollary}{theorem}
\newtheorem{corollary}[corollary]{Corollary}
\aliascntresetthe{corollary}
\theoremstyle{definition}
\newaliascnt{definition}{theorem}
\newtheorem{definition}[definition]{Definition}
\aliascntresetthe{definition}
\theoremstyle{remark}
\newaliascnt{remark}{theorem}

\aliascntresetthe{remark}
\crefname{lemma}{Lemma}{Lemmas}
\crefname{proposition}{Proposition}{Propositions}
\crefname{corollary}{Corollary}{Corollaries}
\crefname{definition}{Definition}{Definitions}
\crefname{remark}{Remark}{Remarks}
\newcommand{\Z}{\mathbb Z}
\newcommand{\N}{\mathbb N}
\newcommand{\R}{\mathbb R}

\newcommand{\calT}{\mathcal T}
\newsavebox{\trominoBox}
\AtBeginDocument{%
  \sbox{\trominoBox}{\tikz[x=1pt,y=1pt]{%
    \draw[fill={rgb,255:red,229;green,128;blue,255},line width=3pt] (0,0) rectangle (45,15);
    \draw[line width=1.5pt] (15,3.75) -- (15,11.25) (30,3.75) -- (30,11.25);
  }}%
}
\newcommand{\tromH}{\mathord{\vcenter{\hbox{\resizebox{!}{1ex}{\usebox{\trominoBox}}}}}}
\newcommand{\tromV}{\mathord{\vcenter{\hbox{\rotatebox{90}{\resizebox{2.5ex}{!}{\usebox{\trominoBox}}}}}}}
\DeclareRobustCommand{\polygonmark}{%
  \tikz[baseline=-0.18ex,x=1.23ex,y=1.2ex]{%
    \draw[fill=figpurple!30,draw=figpurple!65!black,line width=0.45pt,line join=round]
      (0,0.28) -- (0.32,1.35) -- (1.43,1.05) -- (1,0.58)
      -- (1.28,0) -- (0.48,0.12) -- cycle;}}
\providecommand{\leanrev}{66d546be38187d93dcf249a60e308701e4da8eff} 
\leanquotesetup{file=OneTile/Abstract.lean,proof=false,breakable=false,
  sourceurl=https://github.com/slef/one-tile-paper/blob/\leanrev/,
  logo=lean,aboveskip=0pt,belowskip=0pt}
\leanquoteaddunicode{𝒯}{\mathcal{T}}
\newcommand{\leanlogo}{\thinspace\raisebox{-0.15ex}{\includegraphics[height=1.5ex]{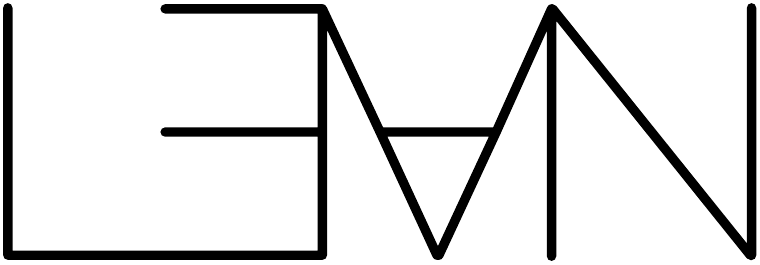}}}
\ExplSyntaxOn
\NewDocumentCommand{\leanident}{m}
  {\texttt{\str_map_inline:nn {#1} {##1\str_if_eq:nnT {##1} {_} {\allowbreak}}}}
\ExplSyntaxOff
\newcommand{\leanthm}[2]{\hyperlink{lean-#1}{\textcolor{docblue!80!black}{\leanquoteref[text=\leanident{#2}]{#2}}}}
\newcommand{\leanstep}[2]{\textcolor{docblue!80!black}{\leanquoteref[file=OneTile/#1.lean,text=\leanident{#2}]{#2}}}
\numberwithin{equation}{section}
\setlist{itemsep=3pt,topsep=5pt}
\let\realbfseries=\bfseries
\def\bfseries{\realbfseries\boldmath}

\providecommand\defn[1]{\textbf{\textit{\boldmath #1}}}

\begin{document}
\maketitle
\begin{abstract}
  We prove co-RE-completeness, and thus undecidability, of the following
  problem: given a single finite (possibly disconnected) polyomino,
  decide whether it tiles the Euclidean plane $\R^2$ by translations and
  rotations, with or without reflections.
  More generally, co-RE-hardness holds for any set of Euclidean motions of
  $\R^2$ containing all translations and quarter-turns, as well as for tiling
  the integer grid $\Z^2$ by lattice translations and quarter-turns (optionally
  with lattice reflections).
  The prototile can be taken to be centrally symmetric.
  The same construction yields a single centrally symmetric disconnected
  polyomino that tiles $\R^2$ by translations and quarter-turns, yet admits no
  periodic tiling even under arbitrary Euclidean motions (including reflections).
  Our results contrast sharply with translational monotiling in $\Z^2$ or
  $\R^2$, which is decidable and always admits a periodic tiling whenever a
  tiling exists.
\end{abstract}

\begin{tcolorbox}[colback=docblue!6!white,colframe=docblue!65!black,boxrule=0.6pt,arc=2pt,left=10pt,right=10pt,top=8pt,bottom=8pt]
  This paper (\protect\href{https://github.com/slef/one-tile-paper/blob/main/paper.texlish}{\texttt{paper.texlish}})
  is the \emph{human half} of a
  \defn{hybrid human/AI paper}: it gives a human-readable overview of the
  results, historical context, proof ideas, and formal theorem statements.
  We have formalized and verified the undecidability proof in Lean~4 (\cref{sec:lean}).
  See \cref{sec:ai} for details of our approach, and
  \protect\href{https://github.com/slef/one-tile-paper}{the repository} \cite{OneTileRepo}
  for the complete Lean code and the companion \emph{AI half}
  (\protect\href{https://slef.github.io/one-tile-paper/slop.pdf}{\texttt{slop.pdf}},
  source \protect\href{https://github.com/slef/one-tile-paper/blob/main/slop.texlish}{\texttt{slop.texlish}})
  with the full technical construction and proofs.
\end{tcolorbox}

\section{Introduction \label{sec:intro}}

Given $k$ shapes (\defn{prototiles}) in $\R^d$ (or $\Z^d$),
can (infinitely many) translated and rotated (and optionally reflected) copies
of those shapes cover all of $\R^d$ (or $\Z^d$) without overlaps?
(Refer to \cref{fig:tiling-decision}.)
For which values of $k$ and $d$ is this problem decidable?
In this paper, we prove undecidability for $k=1$ and $d=2$,
even when the single prototile is a centrally symmetric (disconnected)
\defn{polyomino}---a finite union of unit squares on the integer grid.

\begin{figure}[htbp]
  \centering
  \begin{tikzpicture}[line join=round]
    \def\piecepath{(0,6) -- (1,6) -- (1,4) -- (3,4) -- (3,5) -- (7,5)
      -- (7,6) -- (5,6) -- (5,8) -- (3,8) -- (3,6) -- (2,6)
      -- (2,8) -- (0,8) -- cycle}
    \def\tilepath{\piecepath [rotate around={180:(5,4)}] \piecepath}
    \colorlet{base}{figpurple!82!black}
    \colorlet{turned}{figorange!90!yellow}
    \tikzset{tile/.style={fill=#1,draw=white,line width=0.65pt}}
    \begin{scope}[shift={(0,0.295)},scale=0.50]
      \draw[black!14,line width=0.3pt,step=1] (0,0) grid (10,8);
      \fill[base] \tilepath;
      \begin{scope}
        \clip \tilepath;
        \draw[white!36!base,line width=0.35pt,step=1] (0,0) grid (10,8);
      \end{scope}
      \node[text=black] at (2.5,6.5) {$\star$};
    \end{scope}
    \node[below=5pt,font=\small] at (2.5,0) {Prototile $F$};
    \begin{scope}[shift={(10.05,0.54)},scale=0.27]
      \clip (-15,-2) rectangle (22,15);
      \foreach \i in {-24,-16,...,24} {
        \foreach \j in {-8,0,8,16} {
          \begin{scope}[shift={(\i,\j)}]
            \path[tile=base!25] \tilepath;
            \begin{scope}[shift={(5,3)},rotate=90]
              \path[tile=turned!31] \tilepath;
            \end{scope}
          \end{scope}
        }
      }
      \path[tile=base] \tilepath;
      \begin{scope}[shift={(5,3)},rotate=90]
        \path[tile=turned] \tilepath;
      \end{scope}
      \node[font=\scriptsize] at (2.5,6.5) {$\star$};
    \end{scope}
    \node[below=5pt,font=\small] at (11,0) {Tiling the plane by translations and quarter-turns of $F$};
  \end{tikzpicture}
  \caption{Can the disconnected, centrally symmetric polyomino $F$ on the left
    tile the plane?  Every cell of $F$ has a horizontal neighbor in $F$, so no
    translate can cover the star without overlap.  But a quarter-turned copy
    (orange) fits, and the highlighted pair tiles the plane by periodic
    translation, repeating every $8$ units horizontally and vertically.}%
  \label{fig:tiling-decision}
\end{figure}

The decidability of this tiling problem has a long history, summarized in
\cref{tab:rotations}.
The first undecidability result is Golomb's implementation \cite{Golomb}
of Berger's undecidable Wang tiling problem \cite{Berger},
which works in 2D but requires arbitrarily many connected polyomino prototiles.
In 2D, Ollinger \cite{Ollinger} first reduced the number of prototiles to a
constant, namely 5 connected polyominoes.
This bound was recently improved to 3 connected polygons
\cite{DemaineLangerman2025}, then to 3 connected polyominoes \cite{Stade,KimPlane},
then to 2 connected polygons \cite{Stade},
and finally to 2 polyominoes (one of which is disconnected) by the
MIT--ULB CompGeom Group \cite{Trominoes}.
In 3D and higher dimensions, the record reached 2 connected polycubes
\cite{Trominoes} and finally 1 connected polycube by Demaine and Langerman
\cite{DemaineLangerman2026}, even with translations alone.

In this paper, we reduce the 2D record to the minimum possible number of
prototiles, 1 (disconnected) polyomino, completing the
classification in \cref{tab:rotations}.
This result highlights a sharp threshold compared to tiling by translations
alone in 2D: translational tiling is decidable for 1 (possibly disconnected)
prototile in $\Z^2$ \cite{BN91,Bhattacharya,GTStructure} and $\R^2$
\cite{RationalPolygons} (and every such translational tile of $\Z^2$ or $\R^2$
admits a periodic tiling \cite{Bhattacharya,GTStructure,RationalPolygons}), whereas it is undecidable for 2
disconnected prototiles by a recent result of Yang and Shen \cite{YangShen}.

\begin{table}[tp]
  \centering
  \small
  \renewcommand{\arraystretch}{1.3}
  \renewcommand{\tabularxcolumn}[1]{m{#1}}
  \begin{tabularx}{\textwidth}{c
    >{\hsize=0.65\hsize\linewidth=\hsize\centering\arraybackslash}X
    >{\hsize=1.25\hsize\linewidth=\hsize\centering\arraybackslash}X
    >{\hsize=1.25\hsize\linewidth=\hsize\centering\arraybackslash}X
    >{\hsize=0.85\hsize\linewidth=\hsize\centering\arraybackslash}X}
    \toprule
    \multicolumn{5}{c}{\textbf{Translations + rotations (+ reflections)}} \\
    \midrule
    Prototiles & 1D & 2D & 3D & $d$D ($d\geq4$) \\
    \midrule
    \rowcolor{bggreen}\cellcolor{white}%
    1 & R ($\downarrow$) & \cellcolor{bgblue}co-RE-c (\cref{thm:undecidability}) & \cellcolor{bgred}co-RE-c \cite{DemaineLangerman2026}$^{*}$ & \cellcolor{bgred}co-RE-c \cite{DemaineLangerman2026}$^{*}$ \\
    \rowcolor{bgred}\cellcolor{white}%
    2 & \cellcolor{bggreen}R ($\downarrow$) &
      co-RE-c \cite{Stade}\,\polygonmark$^{*}$\newline
      co-RE-c \cite{Trominoes} & co-RE-c \cite{Trominoes} ($\uparrow$)$^{*}$ & co-RE-c ($\uparrow$)$^{*}$ \\
    \rowcolor{bgred}\cellcolor{white}%
    3 & \cellcolor{bggreen}R ($\downarrow$) &
      co-RE-c \cite{DemaineLangerman2025}\,\polygonmark$^{*}$\newline
      co-RE-c \cite{Stade,KimPlane}$^{*}$ & co-RE-c ($\uparrow$)$^{*}$ & co-RE-c ($\uparrow$)$^{*}$ \\
    \rowcolor{bgred}\cellcolor{white}%
    4 & \cellcolor{bggreen}R ($\downarrow$) & co-RE-c ($\uparrow$)$^{*}$ & co-RE-c ($\uparrow$)$^{*}$ & co-RE-c ($\uparrow$)$^{*}$ \\
    \rowcolor{bgred}\cellcolor{white}%
    5 & \cellcolor{bggreen}R ($\downarrow$) & co-RE-c \cite{Ollinger} ($\uparrow$)$^{*}$ & co-RE-c ($\uparrow$)$^{*}$ & co-RE-c ($\uparrow$)$^{*}$ \\
    \rowcolor{bgred}\cellcolor{white}%
    $n$ & \cellcolor{bggreen}R \cite{GTTwoTiles} & co-RE-c \cite{Berger,Golomb} ($\uparrow$)$^{*}$ & co-RE-c ($\uparrow$)$^{*}$ & co-RE-c ($\uparrow$)$^{*}$ \\
    \bottomrule
  \end{tabularx}
  \caption{Complexity of tiling Euclidean space by translations and rotations,
    with or without reflections, organized as in \cite[Table~2]{Trominoes} and
    \cite[Table~2]{DemaineLangerman2026}.
    Rows bound the number of prototiles; $n$ means an arbitrary finite input set.
    ``R'' (green) denotes decidability and ``co-RE-c'' (red) denotes co-RE-completeness.
    Blue highlights our new 2D one-tile result (\cref{thm:undecidability}).
    In 2D, \polygonmark{} marks results for general polygons;
    all other entries are for polyominoes/polycubes.
    Results marked ``$^*$'' work even when every prototile is connected
    (unmarked results allow disconnected tiles).
    Arrows point to adjacent entries that imply the stated result,
    including connectedness when marked.}%
  \label{tab:rotations}
\end{table}

\begin{theorem}\label{thm:undecidability}
  \leavevmode
  \begin{enumerate}[label=\textup{(\alph*)},leftmargin=2em,topsep=2pt,itemsep=2pt,parsep=0pt]
  \item Tiling $\Z^2$ with a single finite (possibly disconnected) subset of $\Z^2$
     by lattice translations and quarter-turns (with or without lattice
     reflections) is co-RE-complete,%
\footnote{\protect\label{footnote:lean-complete}%
    \leanlogo{} theorem \leanthm{lattice}{tiling_coRE_complete}. See \cref{sec:lean-lattice}.}%
 and hence
     undecidable.%
\footnote{\protect\label{footnote:lean-undecidable}%
    \leanlogo{} theorem \leanthm{lattice}{tiling_undecidable}. See \cref{sec:lean-lattice}.}
  \item Tiling $\R^2$ with a single finite (possibly disconnected) polyomino using
     all real translations together with any set of rotations and/or reflections
     containing all quarter-turns (in particular, all translations and
     rotations, with or without reflections) is co-RE-complete,%
\footnote{\protect\label{footnote:real-complete}%
    \leanlogo{} theorem \leanthm{real}{real_tiling_coRE_complete}. See \cref{sec:lean-real}.}
     and hence undecidable.%
\footnote{\protect\label{footnote:lean-real-undecidable}%
    \leanlogo{} theorem \leanthm{real}{central_real_tiling_undecidable}. See \cref{sec:lean-real}.}
  \item More generally, tiling $\R^2$ with a single finite (possibly disconnected)
     polyomino using any set of Euclidean motions containing all compositions of
     lattice translations and quarter-turns is co-RE-hard,%
\footnote{\protect\label{footnote:lean-real-hard}%
    \leanlogo{} theorem \leanthm{real}{central_real_tiling_coRE_hard}. See \cref{sec:lean-real}.}%
 and
     hence undecidable.\footref{footnote:lean-real-undecidable}
  \end{enumerate}
  In all cases, the prototile can be taken to be centrally
  symmetric.%
\footnote{\protect\label{footnote:lean-central}%
    \leanlogo{} theorems \leanthm{central}{central_tiling_coRE_complete} and
    \leanthm{central}{central_tiling_undecidable} for $\Z^2$ (\cref{sec:lean-central}),
    and \leanthm{real}{central_real_tiling_coRE_complete},
    \leanthm{real}{central_real_tiling_coRE_hard}, and
    \leanthm{real}{central_real_tiling_undecidable} for $\R^2$ (\cref{sec:lean-real}).}
\end{theorem}

\defn{Co-RE} is the complexity class of decision problems whose ``no'' instances
can be recognized in finite time by an algorithm (Turing machine).
A problem is \defn{co-RE-hard} if every co-RE problem can be reduced to it
via a computable many-one reduction,
and \defn{co-RE-complete} if it is also in co-RE.
Because some co-RE problems
(such as ``does a given algorithm run forever?'')\ are undecidable,
every co-RE-hard problem is undecidable.

For lattice motions in $\Z^2$, co-RE membership of tiling follows by compactness
(searching for an uncoverable finite box).
For any translation-invariant set of Euclidean motions in $\R^2$ (closed under
all real translations), co-RE
membership follows via a finite union of lattice compactness checks: every
polyomino tiling induces a tiling of $\R^2$ by unit squares, so (after a single
global rotation) all tiles are axis-aligned and decompose into parallel
unit-width strips; shifting each strip onto the integer grid preserves every
tile's shape and snaps the tiling onto $\Z^2$ using one of finitely many subsets
of the eight lattice isometries.
(Alternatively, for all translations and rotations with or without reflections,
co-RE membership also follows from the general effective-compactness argument
of \cite{DemaineLangerman2026}.)

Like Yang and Shen \cite{YangShen}, we reduce from the problem of completing a
periodic preplacement of $\tromH$ trominoes \cite{Trominoes}.  We adapt their
two-prototile construction (which builds on OpenAI's cyclic tiling encoding
\cite{OpenAI2026}) so that a quarter-turn takes one prototile to the other.
Adapting the 3D key-and-recess construction of Demaine and Langerman \cite{DemaineLangerman2026},
we replace each lattice point of the resulting prototile by a polyomino
with four keys that force a common grid and handedness even under arbitrary
Euclidean motions.  See \cref{sec:overview} for details.

\paragraph{Aperiodicity.}
An \defn{aperiodic monotile} is a single prototile that tiles the plane yet
admits no \defn{periodic} tiling (invariant under at least one nonzero
translation).
Socolar and Taylor \cite{SocolarTaylor} gave the first disconnected aperiodic
monotile.
Smith, Myers, Kaplan, and Goodman-Strauss discovered the first simple-polygon
aperiodic monotile (the hat) \cite{Hat}, which requires reflections,
and a family of connected aperiodic monotiles (Spectres) \cite{Spectre}
that tile the plane without reflections.
Our construction yields the first example of a
(disconnected) \emph{polyomino} aperiodic monotile:

\begin{corollary}\label{cor:aperiodic}
  There exists a single centrally symmetric disconnected polyomino that is an
  aperiodic monotile: it tiles $\Z^2$ (and $\R^2$) by lattice translations and
  quarter-turns, yet admits no periodic tiling of $\Z^2$ or $\R^2$ even under
  arbitrary Euclidean motions (including reflections).%
\footnote{\protect\label{footnote:lean-aperiodic}%
    \leanlogo{} theorem \leanthm{periodic}{aperiodic_tile} for $\Z^2$
    (\cref{sec:lean-periodic}) and theorem \leanthm{real-periodic}{real_aperiodic_tile}
    for $\Z^2$ and $\R^2$ (\cref{sec:lean-real}).}
\end{corollary}

\begin{proof}[Proof sketch]
  By \cref{lem:keys}, for the centrally symmetric prototiles produced by our
  reduction, reflections and other Euclidean motions never help, and any
  periodic tiling (even under arbitrary Euclidean motions) yields a tiling of
  a finite integer torus (cf.\ \cite[Theorem~3.7.1]{GrunbaumShephard}).
  Thus, if every tileable prototile produced by our
  reduction admitted a periodic tiling, we could decide tileability of these
  prototiles by searching in parallel for a tiling of a finite torus and an
  uncoverable finite box, contradicting \cref{thm:undecidability}.
\end{proof}

\paragraph{Open problems.}
The main remaining open problem for one prototile in 2D is whether
undecidability still holds when the single polyomino is required to be
\emph{connected} (and likewise for 2 connected polyominoes,
or for 2--4 connected polyominoes with translations alone).

\section{Formal Verification in Lean \label{sec:lean}}

Instead of giving a traditional proof in prose, we prove \cref{thm:undecidability}
and \cref{cor:aperiodic} via a computer-checkable formalization in the Lean~4 proof
assistant (full source in
\protect\href{https://github.com/slef/one-tile-paper}{the repository} \cite{OneTileRepo}).
The proof is long and technical, so the key point is that a reader does not
need to read the proof---or even most of the definitions---to trust the
results: Lean verifies that all proofs are valid, and
\protect\href{https://github.com/slef/one-tile-paper/blob/main/Audit.lean}{\texttt{Audit.lean}}
checks that they contain no \texttt{sorry} and rely only on Lean's three standard
axioms (\texttt{propext}, \texttt{Classical.choice}, and \texttt{Quot.sound}).

To trust the results, however, we still need to verify that our formal
statements accurately express the mathematical claims of this paper.
To make this easy, we isolate all needed definitions and theorem statements in
a single self-contained file,
\protect\href{https://github.com/slef/one-tile-paper/blob/main/OneTile/Abstract.lean}{\texttt{OneTile/Abstract.lean}},
and walk through them below, typeset directly from that file using
\protect\href{https://github.com/slef/leanquote}{leanquote} \cite{leanquote}.
Each of the ten proofs (omitted below) simply invokes a theorem in
\protect\href{https://github.com/slef/one-tile-paper/blob/main/OneTile/AbstractBridge.lean}{\texttt{OneTile/AbstractBridge.lean}},
which connects these concise statements to the full reduction and need not be
checked by a human.
We present these formal statements first and then give a high-level overview of
the reduction in \cref{sec:overview}.
\protect\href{https://github.com/slef/one-tile-paper/blob/main/Audit.lean}{\texttt{Audit.lean}}
also confirms that none of the public definitions or theorem statements depend
on how we formalized the reduction or periodic tromino completion
\cite{LeanTrominoes}: aside from
\protect\href{https://github.com/slef/one-tile-paper/blob/main/OneTile/AbstractBridge.lean}{\texttt{OneTile/AbstractBridge.lean}},
\protect\href{https://github.com/slef/one-tile-paper/blob/main/OneTile/Abstract.lean}{\texttt{OneTile/Abstract.lean}}
imports only standard Mathlib modules (computability, Euclidean space, affine
isometries, and Lebesgue measure) together with the definitions of
co-RE-hardness and co-RE-completeness in \texttt{LeanWang.CoRE} \cite{LeanWang}:

\leanquote[imports]{}

\subsection{Prototiles}

A \defn{prototile} is a finite list $P$ of points in $\Z^2$.
It is a list (not a set) so that it can be given as input to an algorithm;
order and repetitions are immaterial.
We allow disconnected sets and even the empty list, which never tiles.

\leanquote{Point, Prototile}%

\subsection{Tiling \texorpdfstring{$\Z^2$}{Z\texttwosuperior} \label{sec:lean-tiling-z2}}

A \defn{quarter-turn} is the counterclockwise $90^\circ$ rotation about the
origin, $(x,y) \mapsto (-y,x)$.
\defn{Mirroring} is reflection across the $y$-axis, $(x,y) \mapsto (-x,y)$.
A \defn{lattice rigid motion} applies $k \in \N$ quarter-turns followed by a
lattice translation by a vector $v \in \Z^2$.
A \defn{lattice isometry} is a lattice rigid motion optionally followed by
mirroring.
In Lean, \texttt{f\char`\^[k]} denotes $k$-fold iteration of \texttt{f}; \texttt{(v\ +\ ·)} denotes
translation by $v$, i.e., $p \mapsto v + p$ (with \texttt{·} as the argument
placeholder); and $f \circ g$ denotes function composition (applying $g$ first,
then $f$).

\leanquote{quarterTurn, mirror, latticeRigidMotions, latticeIsometries}%

Representing a \defn{tile} as a subset $T \subseteq \Z^2$, the
\defn{placements} of a prototile $P$ under a set of allowed motions are the
tiles $f(P) = \{f(p) : p \in P\}$ for allowed motions $f$.
A \defn{tiling} of $\Z^2$ is a set $\calT$ of tiles that partition $\Z^2$, i.e.,
each point $z \in \Z^2$ belongs to a unique $T \in \calT$.
Prototile $P$ \defn{tiles} $\Z^2$ if there is a tiling $\calT$ whose tiles
are all placements of $P$.

\leanquote{Placements, IsTiling, Tiles}%

\subsection{Main Theorems for \texorpdfstring{$\Z^2$}{Z\texttwosuperior} \label{sec:lean-lattice}}

It is co-RE-complete to decide whether a prototile $P$ tiles $\Z^2$ via either
lattice rigid motions or lattice isometries.  In other words, we can enumerate
the prototiles that fail to tile, and every co-RE problem reduces to our
problem by a computable many-one reduction (formalized as
\texttt{LeanWang.CoREComplete} in \texttt{lean-{}wang}).  We state undecidability as a separate
corollary so that its statement uses just Mathlib's definition
\texttt{ComputablePred} of a decidable predicate.

\leanquote[hypertarget=lean-lattice]{tiling_coRE_complete, tiling_undecidable}

\subsection{Central Symmetry \label{sec:lean-central}}

A prototile $P$ is \defn{centrally symmetric} if it is invariant under a
$180^\circ$ rotation (half-turn) about some point $c/2$ with $c \in \Z^2$.
Because a half-turn about $c/2$ maps $p$ to $c-p$, we can express central
symmetry using just integer arithmetic.

\leanquote{CentrallySymmetric}%

Both main theorems from \cref{sec:lean-lattice} hold even for centrally symmetric
prototiles.  Because \texttt{ComputablePred} and \texttt{LeanWang.CoREComplete} apply to
predicates on \emph{all} prototiles, we express this restriction as the conjunction
``$P$ is centrally symmetric \emph{and} tiles''.  Because central symmetry of a finite
point set is trivially decidable (e.g., by checking symmetry about its
bounding-box center), any algorithm that decides tileability on nonempty
centrally symmetric prototiles would also decide this conjunction by first
rejecting empty or asymmetric inputs.

\leanquote[hypertarget=lean-central]{central_tiling_coRE_complete, central_tiling_undecidable}

\subsection{Periodicity \label{sec:lean-periodic}}

A vector $v \in \Z^2$ is a \defn{period} of a tiling $\calT$ of $\Z^2$ if
translating every tile $T$ by $v$ (into $\{p + v : p \in T\}$)
preserves~$\calT$.

\leanquote{IsPeriod}%

The lattice version of \cref{cor:aperiodic} combines \emph{both} motion sets: our
centrally symmetric prototile tiles via lattice rigid motions (without
reflections), yet admits no nonzero period even via lattice isometries
(with reflections).

\leanquote[hypertarget=lean-periodic]{aperiodic_tile}

\subsection{Tiling \texorpdfstring{$\R^2$}{R\texttwosuperior}}

The \defn{solid body} of a prototile $P$ (its polyomino in $\R^2$) is the union
of the closed unit squares $p+[0,1]^2$ for $p \in P$.  In particular,
if $P$ is centrally symmetric about $c/2$, then its solid body is centrally
symmetric about $(c+(1,1))/2$.
We use Mathlib's \texttt{EuclideanSpace} for $\R^2$, writing \texttt{q\ i} for coordinate
$i \in \{0,1\}$ of a point $q \in \R^2$, and \texttt{toReal} for the inclusion
of $\Z^2$ in $\R^2$ (where \texttt{!}$_2$\texttt{[...]} constructs a Euclidean vector equipped
with the $\ell_2$ norm).

\leanquote{RealPoint, toReal, Solid}%

A \defn{Euclidean motion} is an affine isometry from $\R^2$ onto itself
(Mathlib's \texttt{AffineIsometryEquiv}; in the notation below, $\simeq$ denotes a
bijection, the superscripts mean affine and isometric, and $[\R]$ specifies real
scalars).  An affine map is determined by the images of $(0,0)$, $(1,0)$, and
$(0,1)$, so it suffices to specify its action on $\Z^2$.  A \defn{real lattice
rigid motion} is a Euclidean motion extending a $\Z^2$ lattice rigid motion.

\leanquote{Motion, realLatticeRigidMotions}%

The following definitions of placements, tilings, and periodicity directly
parallel the $\Z^2$ definitions in \cref{sec:lean-tiling-z2} and \cref{sec:lean-periodic},
replacing $P$ with \texttt{Solid\ P} and requiring unique coverage of $\R^2$ \emph{almost
everywhere} with respect to Lebesgue measure (so copies may share edges and
vertices).
In Lean, $\forall^{\mathrm{m}} p\,\partial\,\texttt{MeasureTheory.volume}$
quantifies over almost every $p$ with respect to Lebesgue measure.

\leanquote{RealPlacements, IsRealTiling, RealTiles, IsRealPeriod}%


Finally, a set of Euclidean motions is \defn{translation-invariant} if it is
closed under any real translation (adding any $v \in \R^2$).

\leanquote{TranslationInvariant}%

\subsection{Main Theorems for \texorpdfstring{$\R^2$}{R\texttwosuperior} \label{sec:lean-real}}

For \emph{any} fixed set of Euclidean motions containing all real lattice rigid
motions (in particular, arbitrary translations and rotations, with or without
reflections), deciding whether a centrally symmetric polyomino tiles $\R^2$ is
co-RE-hard (\texttt{LeanWang.CoREHard}, from \texttt{lean-{}wang}) and hence undecidable.
Whenever the motion set is also translation-invariant (closed under all real
translations), tileability is
co-RE-complete (both with and without the central-symmetry restriction).

\leanquote[hypertarget=lean-real]{real_tiling_coRE_complete, central_real_tiling_coRE_complete, central_real_tiling_coRE_hard, central_real_tiling_undecidable}

Finally, the full version of \cref{cor:aperiodic} gives a single centrally symmetric
prototile that tiles both $\Z^2$ and $\R^2$ by lattice translations and
quarter-turns, yet admits no nonzero period in $\Z^2$ or $\R^2$ even under
arbitrary Euclidean motions (including reflections).

\leanquote[hypertarget=lean-real-periodic]{real_aperiodic_tile}


\section{Proof Overview \label{sec:overview}}

\begin{figure}[!htbp]
  \centering
  \begin{tikzpicture}[>=Latex,font=\small]
    \begin{scope}[shift={(-0.56,-0.56)},x=0.28cm,y=0.28cm]
      \draw[black!35,thin] (0,0) grid[step=0.28cm] (4,4);
      \foreach \x/\y/\w/\h in {0/3/3/1,3/1/1/3} {
        \draw[fill=black!80,rounded corners=0.6pt]
          (\x+0.07,\y+0.07) rectangle (\x+\w-0.07,\y+\h-0.07);
      }
    \end{scope}
    \foreach \s/\angle/\flip/\col in {3.38/0/1/figpurple,4.72/90/-1/figgreen} {
      \begin{scope}[shift={(\s,0)},x=0.28cm,y=0.28cm]
        \draw[black!25,thin] (-2,-2) grid[step=0.28cm] (2,2);
        \begin{scope}
          \clip (-2,-2) rectangle (2,2);
          \begin{scope}[rotate=\angle,yscale=\flip]
            \foreach \x/\y in {-2/-2,0/-2,-3/-1,-1/-1,1/-1,-2/0,0/0,-3/1,-1/1,1/1} {
              \draw[draw=\col,fill=\col!16,rounded corners=1.3pt,semithick]
                (\x+0.08,\y+0.08) rectangle (\x+1.92,\y+0.92);
            }
          \end{scope}
        \end{scope}
        \foreach \x/\y in {-2/-2,0/-2,-1/-1,1/-1,-2/0,0/0,-1/1,1/1} {
          \fill (\x+0.5,\y+0.5) circle (1.1pt);
        }
      \end{scope}
    }
    \begin{scope}[shift={(8.92,0)},x=0.23cm,y=0.23cm]
      \foreach \x in {-4,0,4} {
        \pic at (\x,0) {test cells};
        \pic at (\x,0) {test outline};
      }
    \end{scope}
    \begin{scope}[shift={(13.365,0)},x=0.035cm,y=0.035cm]
      \fill[figpurple!22] (-15,-15) rectangle (15,15);
      \foreach \a in {0,90,180,270} {
        \begin{scope}[rotate=\a]
          \fill[white] (-7,-15) rectangle (-6,-10) (-7,-10) rectangle (-3,-7);
          \fill[figorange!85] (6,-15) rectangle (7,-20) (3,-20) rectangle (7,-23);
          \draw[figpurple!90!black,semithick] (-15,-15) -- (-7,-15)
            -- (-7,-7) -- (-3,-7) -- (-3,-10) -- (-6,-10)
            -- (-6,-15) -- (6,-15) -- (6,-20) -- (3,-20) -- (3,-23)
            -- (7,-23) -- (7,-15) -- (15,-15);
        \end{scope}
      }
    \end{scope}
    \draw[->,semithick] (0.81,0) -- node[above,font=\footnotesize] {\cref{lem:simultaneous}} (2.57,0);
    \draw[->,semithick] (5.53,0) -- node[above,font=\footnotesize] {\cref{lem:combine}} (7.29,0);
    \draw[->,semithick] (10.55,0) -- node[above,font=\footnotesize] {\cref{lem:keys}} (12.31,0);
    \node[align=center] at (0,-1.17) {Periodic tromino\\completion (\S\ref{sec:completion})};
    \node[align=center] at (4.05,-1.17) {Simultaneous\\tiling (\S\ref{sec:simultaneous})};
    \node[align=center] at (8.92,-1.17) {One prototile\\for $\Z^2$ (\S\ref{sec:combine})};
    \node[align=center] at (13.365,-1.17) {One polyomino for $\R^2$\\(detail, \S\ref{sec:euclidean})};
  \end{tikzpicture}
  \caption{Overview of the three computable reductions from periodic tromino
    completion (\cref{sec:completion}) to monotiling $\R^2$ under arbitrary Euclidean
    motions (\cref{sec:euclidean}).}%
  \label{fig:overview}
\end{figure}
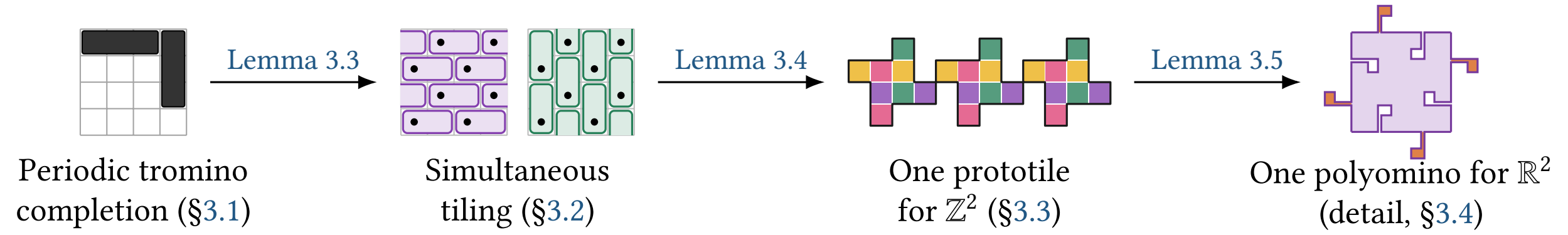

\noindent
We prove \cref{thm:undecidability} via three computable reductions, as summarized in
\cref{fig:overview}:
\begin{enumerate}[start=0]
\item We start from \defn{periodic tromino completion} (\cref{sec:completion}), proved
   co-RE-complete in \cite[Theorem~5.7]{Trominoes}: given a periodic
   preplacement of nonoverlapping $\tromH$ trominoes in $\Z^2$, decide whether
   the remaining cells can be tiled by $\tromH$ trominoes.
\item We reduce this problem to \defn{simultaneous tiling} on an $M\times M$ torus
   (\cref{sec:simultaneous}): we construct a family of ``test'' tiles such that, if a
   single set of translation vectors tiles the torus separately with each test
   tile, then that set must encode the preplacement; completing the
   preplacement then corresponds to tiling the translation vectors, viewed as
   a point set and repeated periodically across $\Z^2$, by copies of a spaced
   $\tromH$ tromino (three equally spaced collinear points).
\item We pack the test tiles and the spaced $\tromH$ tromino into a single centrally
   symmetric (disconnected) prototile for $\Z^2$ that tiles by lattice
   translations and quarter-turns if and only if the simultaneous tiling
   instance has a solution (\cref{sec:combine}).
\item We replace each lattice point of this prototile by a chiral $30\times30$
   polyomino whose interlocking ``keys'' lock all tiles onto a common grid with
   the same chirality, extending the reduction from lattice rigid motions on
   $\Z^2$ to arbitrary Euclidean motions (including continuous rotations and
   reflections) on $\R^2$ (\cref{sec:euclidean}).
\end{enumerate}

\noindent
Each reduction preserves solvability in both directions.

In this section, we give the high-level intuition and illustrate the main ideas on
simplified examples.  For full technical details and proofs, see the companion
AI half (\protect\href{https://slef.github.io/one-tile-paper/slop.pdf}{\texttt{slop.pdf}}) and
the internal Lean~4 proof modules (linked in the footnotes below, beyond the
public abstract statements of \cref{sec:lean}).

\subsection{Periodic Tromino Completion \label{sec:completion}}

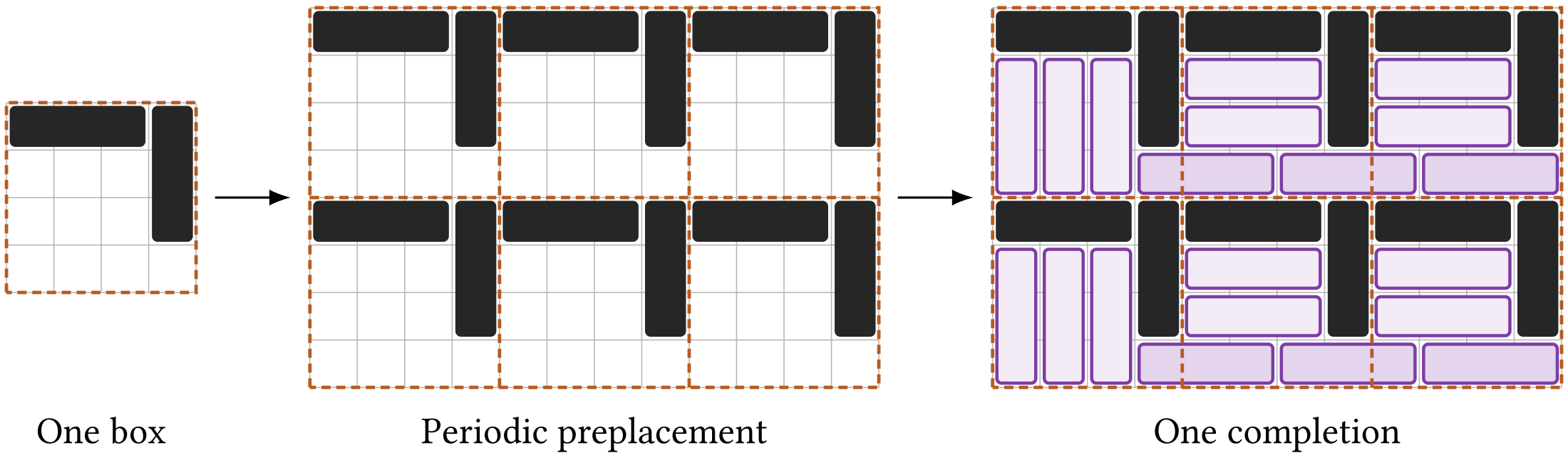
\begin{figure}[htbp]
  \centering
  \begin{tikzpicture}[x=0.44cm,y=0.44cm,>=Latex,font=\small]
    \tikzset{%
      fixed/.style={fill=black!85,draw=black!85,line width=0.55pt,rounded corners=1.2pt},
      added/.style={fill=figpurple!10,draw=figpurple!95!black,line width=0.85pt,rounded corners=1.2pt},
      period/.style={draw=figorange!85!black,line width=0.9pt,dash pattern=on 2.4pt off 1.5pt},
      board/.style={draw=black!28,line width=0.3pt}}%
    \begin{scope}[shift={(0,2)}]
      \draw[board] (0,0) grid[step=0.44cm] (4,4);
      \draw[fixed] (0.09,3.09) rectangle (2.91,3.91);
      \draw[fixed] (3.09,1.09) rectangle (3.91,3.91);
      \draw[period] (0,0) rectangle (4,4);
    \end{scope}
    \foreach \s in {6.4,20.8} {
      \begin{scope}[shift={(\s,0)}]
        \draw[board] (0,0) grid[step=0.44cm] (12,8);
      \end{scope}
    }
    \foreach \row in {0,4} {
      \begin{scope}[shift={(0,\row)}]
        \foreach \x in {0,4,8} {
          \foreach \s in {6.4,20.8} {
            \draw[fixed] (\s+\x+0.09,3.09) rectangle (\s+\x+2.91,3.91);
            \draw[fixed] (\s+\x+3.09,1.09) rectangle (\s+\x+3.91,3.91);
          }
        }
        \foreach \x in {0,1,2} {
          \draw[added] (20.8+\x+0.09,0.09) rectangle (20.8+\x+0.91,2.91);
        }
        \foreach \x/\y/\shadelevel in {4/1/10,4/2/10,8/1/10,8/2/10,
                                        3/0/22,6/0/22,9/0/22} {
          \draw[added,fill=figpurple!\shadelevel]
            (20.8+\x+0.09,\y+0.09) rectangle (20.8+\x+2.91,\y+0.91);
        }
      \end{scope}
    }
    \foreach \s in {6.4,20.8} {
      \begin{scope}[shift={(\s,0)}]
        \draw[period] (0,0) rectangle (12,8) (4,0) -- (4,8) (8,0) -- (8,8) (0,4) -- (12,4);
      \end{scope}
    }
    \foreach \x in {4,18.4} {
      \draw[->,semithick] (\x+0.4,4) -- ++(1.6,0);
    }
    \node[below=4pt] at (2,0) {One box};
    \node[below=4pt] at (12.4,0) {Periodic preplacement};
    \node[below=4pt] at (26.8,0) {One completion};
  \end{tikzpicture}
  \caption{The black trominoes repeat every four rows and columns.  The purple trominoes complete the tiling.}%
  \label{fig:parity}
\end{figure}

In this paper, a \defn{(straight) tromino} is the $1\times3$ polyomino $\tromH$
(three consecutive points in a row or column of $\Z^2$).  In the \defn{tromino
completion} problem, we are given a collection of nonoverlapping preplaced
trominoes in $\Z^2$ and wish to determine whether the remaining cells can be
tiled by trominoes.  For finitely many preplaced trominoes, this problem is
NP-complete \cite[Theorem~5.9]{Trominoes}.  Instead, we use a \defn{periodic
preplacement}, as illustrated in \cref{fig:parity}: given finitely many trominoes
and two linearly independent integer vectors, preplace all translates of those
trominoes by integer linear combinations of the two vectors.  This version is
co-RE-complete:

\begin{theorem}[{MIT--ULB CompGeom Group \cite[Theorem~5.7]{Trominoes}}]\label{thm:completion}
  Given a periodic preplacement of nonoverlapping trominoes in $\Z^2$,
  deciding whether the preplacement can be completed to a tiling of $\Z^2$ by
  trominoes is co-RE-complete, and hence undecidable.%
\footnote{\protect\label{footnote:source}%
    \leanlogo{} \leanstep{Hardness}{OneTile.source_hard} gives the hardness
    direction we need, imported from the full co-RE-completeness formalization
    in \protect\href{https://github.com/edemaine/lean-trominoes}{lean-trominoes} \cite{LeanTrominoes}.}
\end{theorem}

A completion need not have the same periods as the preplacement.
For example, the preplacement in \cref{fig:parity} has period $4$ in each
coordinate.  A completion with those periods would partition the $10$
uncovered cells in each $4\times4$ period into triples, which is impossible
because $10$ is not divisible by $3$; the completion shown
repeats every $12$ columns and $4$ rows.

\subsection{Simultaneous Tiling \label{sec:simultaneous}}

Our first reduction converts periodic tromino completion into an
intermediate problem on the discrete $M\times M$ torus $(\Z/M\Z)^2$ (an
$M\times M$ grid with opposite sides identified).  We ask for a single set
$E_0\subseteq(\Z/M\Z)^2$ of translation vectors that separately tiles the torus
with each tile in a given family, while also allowing its periodic extension to
$\Z^2$ to be tiled by spaced trominoes.  To define this problem precisely, we
need some notation and terminology.

For sets $A,B$ of points, their \defn{Minkowski sum} is
$A+B=\{a+b:a\in A,\,b\in B\}$ (with shorthand $A+b$ for a single translate
$A+\{b\}$), and we write $A\oplus B$ when all sums $a+b$ are distinct (equivalently, the
translates $A+b$ for $b\in B$, or $a+B$ for $a\in A$, are pairwise disjoint).

\begin{figure}[!htbp]
  \centering
  \begin{tikzpicture}[x=0.43cm,y=0.43cm,>=Latex,font=\small]
    \foreach \s/\angle/\dist/\col/\name in
      {0/0/1/figpurple/\tromH,8/0/2/figpurple/2\,\tromH,
       18/90/1/figgreen/\tromV,26/90/2/figgreen/2\,\tromV} {
      \begin{scope}[shift={(\s,0)}]
        \begin{scope}[rotate=\angle]
          \draw[\col,very thick] (-\dist,0) -- (\dist,0);
          \foreach \x in {-2,...,2} {
            \foreach \y in {-2,...,2} {
              \fill[black!30] (\x,\y) circle (1.05pt);
            }
          }
          \foreach \x in {-\dist,0,\dist} {
            \draw[draw=\col,fill=\col!14,line width=0.8pt,rounded corners=2.5pt]
              (\x-0.41,-0.41) rectangle (\x+0.41,0.41);
            \fill[black!90] (\x,0) circle (1.75pt);
          }
        \end{scope}
        \node[below=3pt] at (0,-2.41) {$\name$};
      \end{scope}
    }
    \foreach \x in {4,22} {
      \draw[->,semithick] (\x-1,0) -- node[above] {$\times 2$} (\x+1,0);
    }
  \end{tikzpicture}
  \caption{Scaling $\tromH$ and $\tromV$ by $d=2$.  Only the three black
    points belong to each tromino; the colored line merely indicates that they
    belong to the same tile.}%
  \label{fig:spacing}
\end{figure}
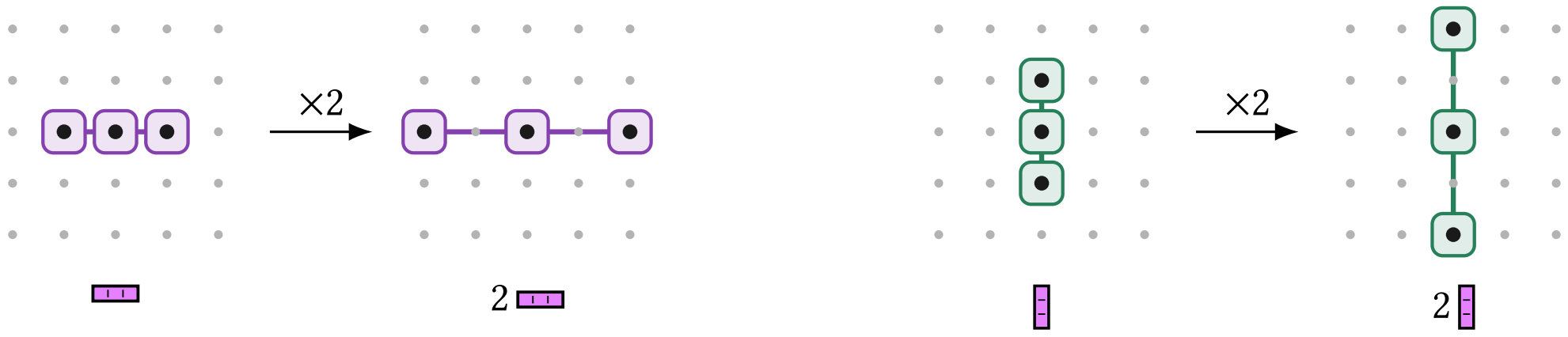

We write the two orientations of a tromino as
$\tromH=\{(-1,0),(0,0),(1,0)\}$ and $\tromV=\{(0,-1),(0,0),(0,1)\}$.
A \defn{spaced tromino} is a translate of $d\,\tromH$ or $d\,\tromV$
in $\Z^2$ for a positive integer spacing $d$ (\cref{fig:spacing}).

\begin{definition}[Simultaneous tiling]\label{def:simultaneous}
  Given positive integers $M,d$ and a family $\calT$ of subsets of
  $(\Z/M\Z)^2$ closed under quarter-turns, decide whether there is
  an $E_0\subseteq(\Z/M\Z)^2$ such that
  \begin{enumerate}
  \item for each $T\in\calT$, $E_0$ passes the \defn{test} $E_0\oplus T=(\Z/M\Z)^2$,
     i.e., the translates $T+e$ for $e\in E_0$ tile $(\Z/M\Z)^2$; and
  \item the periodic extension $E=\{z\in\Z^2:z\bmod M\in E_0\}$ can be
     tiled (not necessarily periodically) by translates of $d\,\tromH$ and
     $d\,\tromV$.%
\footnote{\protect\label{footnote:simultaneous-def}%
    \leanlogo{} \leanstep{ReductionMap}{Numerical.Problem} additionally requires
    a nonempty family of nonempty test tiles.  See
    \leanstep{Effective}{Numerical.Feasible} for the two conditions on $E_0$.}
  \end{enumerate}
\end{definition}

\begin{figure}[!htbp]
  \centering
  \begin{tikzpicture}[x=0.46cm,y=0.46cm,font=\small]
    \tikzset{%
      dom/.style={line width=0.8pt,rounded corners=2.5pt},
      gridlines/.style={draw=black!30,line width=0.3pt},
      period/.style={draw=figorange!90!black,line width=1pt,dash pattern=on 3pt off 1.5pt},
      pics/dots/.style={code={
        \foreach \x/\y in {0/0,2/0,1/1,3/1,0/2,2/2,1/3,3/3} {
          \fill[black!90] (\x+0.5,\y+0.5) circle (1.75pt);
        }
      }}}%
    \foreach \s in {0,6,12} {
      \begin{scope}[shift={(\s,0)}]
        \draw[gridlines] (0,0) grid[step=0.46cm] (4,4);
      \end{scope}
    }
    \begin{scope}[shift={(6,0)}]
      \clip (0,0) rectangle (4,4);
      \foreach \x/\y in {0/0,2/0,-1/1,1/1,3/1,0/2,2/2,-1/3,1/3,3/3} {
        \draw[dom,draw=figpurple,fill=figpurple!14]
          (\x+0.08,\y+0.08) rectangle (\x+1.92,\y+0.92);
      }
    \end{scope}
    \begin{scope}[shift={(12,0)}]
      \clip (0,0) rectangle (4,4);
      \foreach \y/\x in {0/0,2/0,-1/1,1/1,3/1,0/2,2/2,-1/3,1/3,3/3} {
        \draw[dom,draw=figgreen,fill=figgreen!14]
          (\x+0.08,\y+0.08) rectangle (\x+0.92,\y+1.92);
      }
    \end{scope}
    \foreach \s in {0,6,12} {
      \pic at (\s,0) {dots};
    }
    \draw[period] (0,0) rectangle (4,4);
    \begin{scope}[shift={(19,-2)}]
      \draw[gridlines] (0,0) grid[step=0.46cm] (8,8);
      \draw[period] (0,0) rectangle (8,8) (4,0) -- (4,8) (0,4) -- (8,4);
      \foreach \y in {0.5,2.5,4.5,6.5} {
        \draw[figpurple,very thick] (0.5,\y) -- (4.5,\y) (6.5,\y) -- (8.4,\y);
      }
      \foreach \x in {1.5,3.5,5.5,7.5} {
        \draw[figgreen,very thick,preaction={draw=white,line width=3pt}]
          (\x,1.5) -- (\x,5.5) (\x,7.5) -- (\x,8.4);
      }
      \foreach \x in {0,2,4,6} {
        \foreach \y in {0,2,4,6} {
          \foreach \a/\col in {0/figpurple,1/figgreen} {
            \draw[dom,draw=\col,fill=\col!14]
              (\x+\a+0.09,\y+\a+0.09) rectangle (\x+\a+0.91,\y+\a+0.91);
          }
        }
      }
      \foreach \x/\y in {0/0,4/0,0/4,4/4} {
        \pic at (\x,\y) {dots};
      }
    \end{scope}
    \node[below=3pt] at (2,0) {$E_0$};
    \node[below=3pt] at (8,0) {$E_0\oplus T_1$};
    \node[below=3pt] at (14,0) {$E_0\oplus T_2$};
    \node[below=3pt] at (23,-2) {Tiling of $E$};
  \end{tikzpicture}
  \caption{The dots in $E_0$ specify the translations in both domino
    tilings.  Dashed $4\times4$ squares outline $E_0$ (at left) and four
    repeated copies of $E_0$ (at right).
    Each colored line joins three points of $E$ to form a spaced tromino.}%
  \label{fig:simultaneous}
\end{figure}
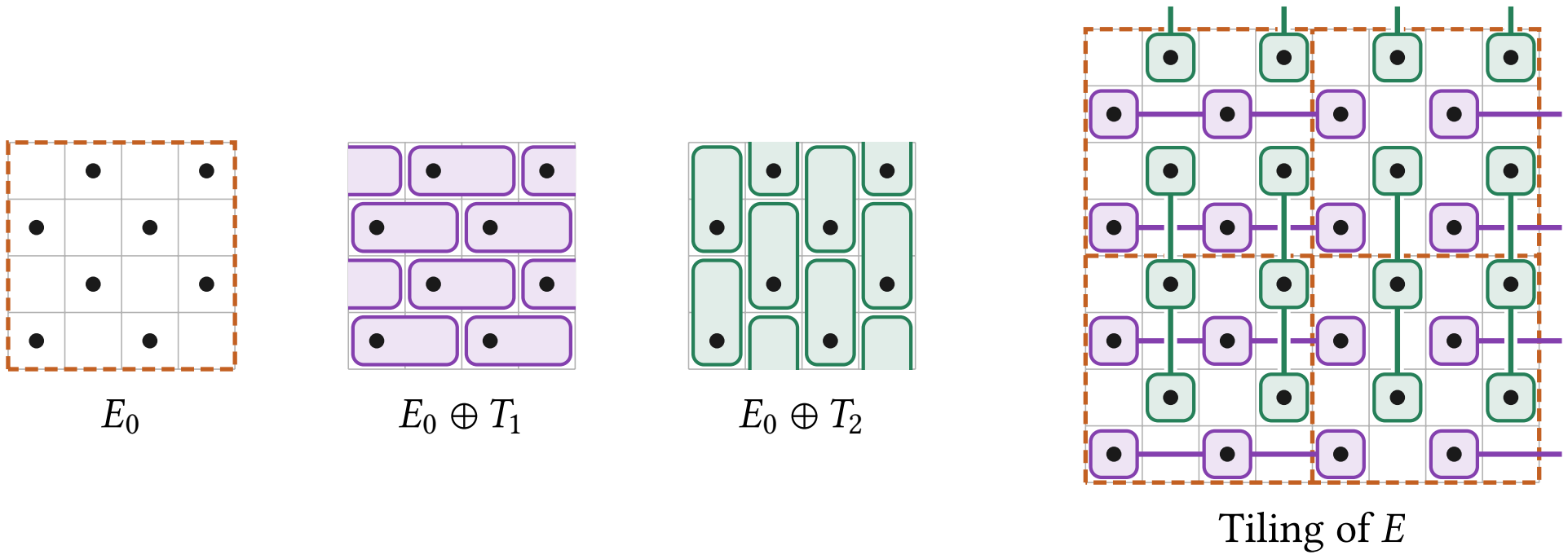

\cref{fig:simultaneous} introduces a running example with $M=4$, $d=2$, and four
domino tests $\calT=\{\pm T_1,\pm T_2\}$, where $T_1=\{(0,0),(1,0)\}$ is
horizontal and $T_2=\{(0,0),(0,1)\}$ is vertical.
Color the $4\times4$ torus as a checkerboard and let $E_0$ consist of the eight
black squares.  Pairing each black square with its right neighbor gives a tiling
by $T_1$, and pairing it with its upper neighbor gives a tiling by $T_2$.
Because $-T_i$ is a translate of $T_i$, $E_0$ passes all four tests.
In fact, the tests determine $E_0$ up to translation: the test for
$T_1$ requires every pair of horizontally adjacent squares to contain
exactly one point of $E_0$, and $T_2$ imposes the same condition vertically.
To tile $E$ by $2\,\tromH$ and $2\,\tromV$, consider the points of $E$ in
$\{0,\ldots,5\}^2$: the nine points with both coordinates even form
three copies of $2\,\tromH$, and the nine with both coordinates odd form
three copies of $2\,\tromV$; translating these six trominoes by $6\Z^2$
tiles $E$.

In general, because $(\Z/M\Z)^2$ is finite, we can enumerate all subsets
$E_0\subseteq(\Z/M\Z)^2$
that pass every test in~$\calT$.  The difficulty is Condition~2: by
\cref{thm:completion} and the following reduction, it is undecidable whether any
of the resulting periodic extensions $E$ can be tiled by $d\,\tromH$ and
$d\,\tromV$.

\begin{lemma}[Encoding the preplacement]\label{lem:simultaneous}
  Given a periodic preplacement of trominoes, we can compute an instance of
  simultaneous tiling that has a solution if and only if the preplacement
  can be completed.%
\footnote{\protect\label{footnote:simultaneous}%
    \leanlogo{} \leanstep{MaskReduction}{Mask.source_reduction}.
    }
\end{lemma}

\begin{figure}[!htbp]
  \centering
  \begin{tikzpicture}[x=0.32cm,y=0.32cm,>=Latex,font=\small]
    \tikzset{period/.style={draw=figorange!85!black,line width=0.9pt,dash pattern=on 2.4pt off 1.5pt}}
    \fill[black!85] (0,6) rectangle (6,8);
    \fill[black!85] (6,2) rectangle (8,8);
    \draw[black!45,thin] (0,0) grid[step=0.64cm] (8,8);
    \draw[period] (0,0) rectangle (8,8);
    \foreach \s/\w in {11/8,22/24} {
      \begin{scope}[shift={(\s,0)}]
        \draw[black!14,very thin] (0,0) grid[step=0.32cm] (\w,8);
        \draw[black!45,thin] (0,0) grid[step=0.64cm] (\w,8);
        \draw[period] (0,0) rectangle (\w,8);
      \end{scope}
    }
    \begin{scope}[shift={(11,0)}]
      \foreach \x/\y in {0/3,1/3,2/3,3/3,3/2,3/1} {
        \draw[figorange!85!black,thick,-{Latex[length=2.7pt,width=3.5pt]}]
          (2*\x+0.25,2*\y+0.5) -- ++(1,0);
      }
    \end{scope}
    \begin{scope}[shift={(22,0)}]
      \draw[period] (8,0) -- (8,8) (16,0) -- (16,8);
      \foreach \s in {0,8,16} {
        \draw[very thick] (\s+1.5,6.5) -- ++(4,0);
        \draw[very thick] (\s+7.5,2.5) -- ++(0,4);
      }
      \foreach \x in {0,1,2} {
        \draw[figpurple,very thick] (2*\x+0.5,0.5) -- ++(0,4);
      }
      \foreach \x/\y in {4/1,4/2,8/1,8/2,3/0,6/0,9/0} {
        \draw[figpurple,very thick] (2*\x+0.5,2*\y+0.5) -- ++(4,0);
      }
    \end{scope}
    \foreach \s in {11,22,30,38} {
      \foreach \x/\y in {0/0,1/0,2/0,3/0,0/1,1/1,2/1,0/2,1/2,2/2} {
        \draw[figpurple,thick,fill=white] (\s+2*\x+0.5,2*\y+0.5) circle (2.2pt);
      }
      \foreach \x/\y in {0/3,1/3,2/3,3/3,3/2,3/1} {
        \fill (\s+2*\x+1.5,2*\y+0.5) circle (2.4pt);
      }
    }
    \foreach \x in {8,19} {
      \draw[->,semithick] (\x+0.5,4) -- ++(2,0);
    }
    \node[below=3pt] at (4,0) {Coloring $c$};
    \node[below=3pt] at (15,0) {One period of $E_c$};
    \node[below=3pt] at (34,0) {Tiling $E_c$ by spaced trominoes};
  \end{tikzpicture}
  \caption{Encoding the preplacement and completion in \cref{fig:parity}.
    In each $2\times2$ block, a white cell gives a hollow dot at the
    lower left and a black cell a solid dot at the lower right.}%
  \label{fig:shift}
\end{figure}
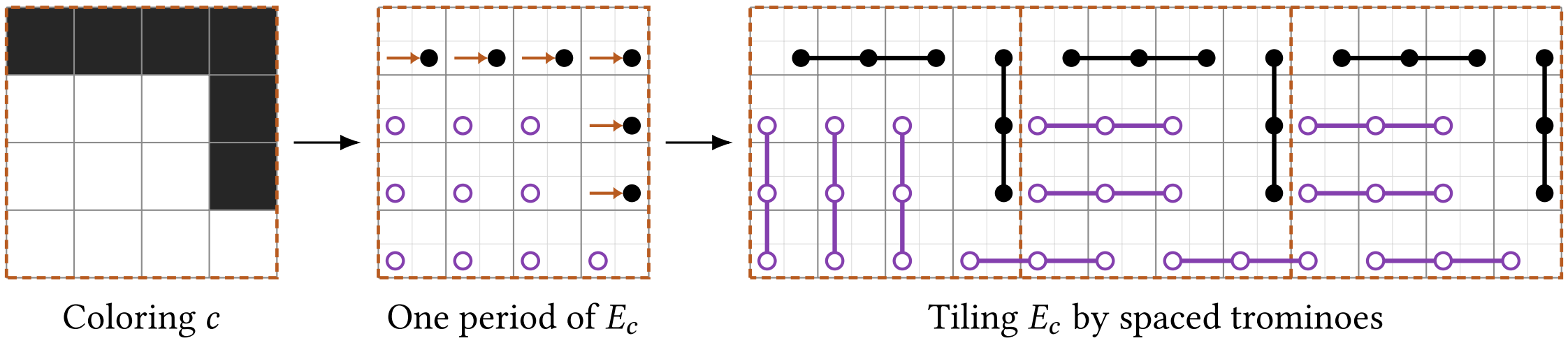

\cref{fig:shift} illustrates the main idea via a simplified encoding of the
periodic preplacement from \cref{fig:parity}.  To turn a tromino
completion into a spaced-tromino tiling, color the preplaced cells black and
the remaining cells white; then any completion is a tiling of
$\Z^2$ by \defn{monochromatic} trominoes (each covering three cells of the same
color).  We encode this 2-coloring $c$ as a periodic point set $E_c\subseteq\Z^2$ by
doubling both coordinates and using the parity of the $x$ coordinate to
record the color: a white cell $(x,y)$ contributes $(2x,2y)$ (even $x$
coordinate) to $E_c$, and a black cell $(x,y)$ contributes $(2x+1,2y)$ (odd
$x$ coordinate).  Each monochromatic tromino then becomes a copy of
$2\,\tromH$ or $2\,\tromV$ in $E_c$.

To recover a tromino completion from a spaced-tromino tiling of this fixed set
$E_c$, observe that the three points of any copy of $2\,\tromH$ or $2\,\tromV$
have the same coordinate parities, so undoing the shift
and scaling recovers a monochromatic tromino tiling; replacing its black
trominoes by the preplacement yields a completion.

In the general reduction, however, we do not know $E_0$; it is part of the
simultaneous-tiling solution we are looking for.  Instead, we need to ensure
that any $E_0$ passing the translation-invariant tests in $\calT$ encodes the
preplacement.
To achieve this, the full reduction uses a much larger spacing $d$ and many additional
colors---encoded by residue classes modulo $d$ rather than just parity---to
record coordinates and pin down the preplaced trominoes.
Specifically, we adapt the construction of Yang and Shen \cite{YangShen}, which
builds on OpenAI's cyclic tiling encoding \cite{OpenAI2026} (also used to prove
undecidability of 3D translational monotiling \cite{DemaineLangerman2026}).

Yang and Shen use two translational prototiles, with different tromino spacings
and a rectangular torus $\Z/M_x\Z\times\Z/M_y\Z$.
Reducing to a single prototile with quarter-turns poses two main obstacles:
(1)~a quarter-turn swaps horizontal and vertical spaced trominoes, forcing the
\emph{same} spacing $d$ in both directions and a square torus $(\Z/M\Z)^2$; and
(2)~packing the tests into one symmetric tile requires
$\calT$ to be closed under quarter-turns even though the preplacement and
coordinate constraints are directional.
We overcome the first obstacle via the Chinese Remainder Theorem, splitting
$(\Z/M\Z)^2$ into independent 2D tori including $(\Z/p\Z)^2$ and $(\Z/q\Z)^2$
for coprime divisors $p,q$ of $M$, and tracking $x$ along the horizontal
coordinate of $(\Z/p\Z)^2$ and $y$ along the vertical coordinate of
$(\Z/q\Z)^2$, while ignoring the other coordinate of each torus.
We overcome the second obstacle with a nonconstant ``frame'' variable (in another
2D torus $(\Z/r\Z)^2$ for a coprime divisor $r$ of $M$) that selects an orientation: each directional test is guarded so that
it applies only when the frame varies along a designated direction, while the
intended solution keeps the frame constant in the perpendicular direction
so that the $90^\circ$-rotated tests are automatically satisfied.

\subsection{Combining the Tests into One Prototile \label{sec:combine}}

\begin{lemma}[Combining the tests]\label{lem:combine}
  Given an instance of simultaneous tiling, we can compute a
  finite centrally symmetric (disconnected) set $F\subset\Z^2$ that
  tiles $\Z^2$ by lattice rigid motions if and only if the instance
  has a solution.%
\footnote{\protect\label{footnote:combine}%
    \leanlogo{} \leanstep{ReductionMap}{Numerical.output_comp},
    \leanstep{ReductionMap}{Numerical.output_correct}, and
    \leanstep{ReductionMap}{Numerical.output_shape} give computability,
    tileability, and symmetry, respectively.
    }
\end{lemma}

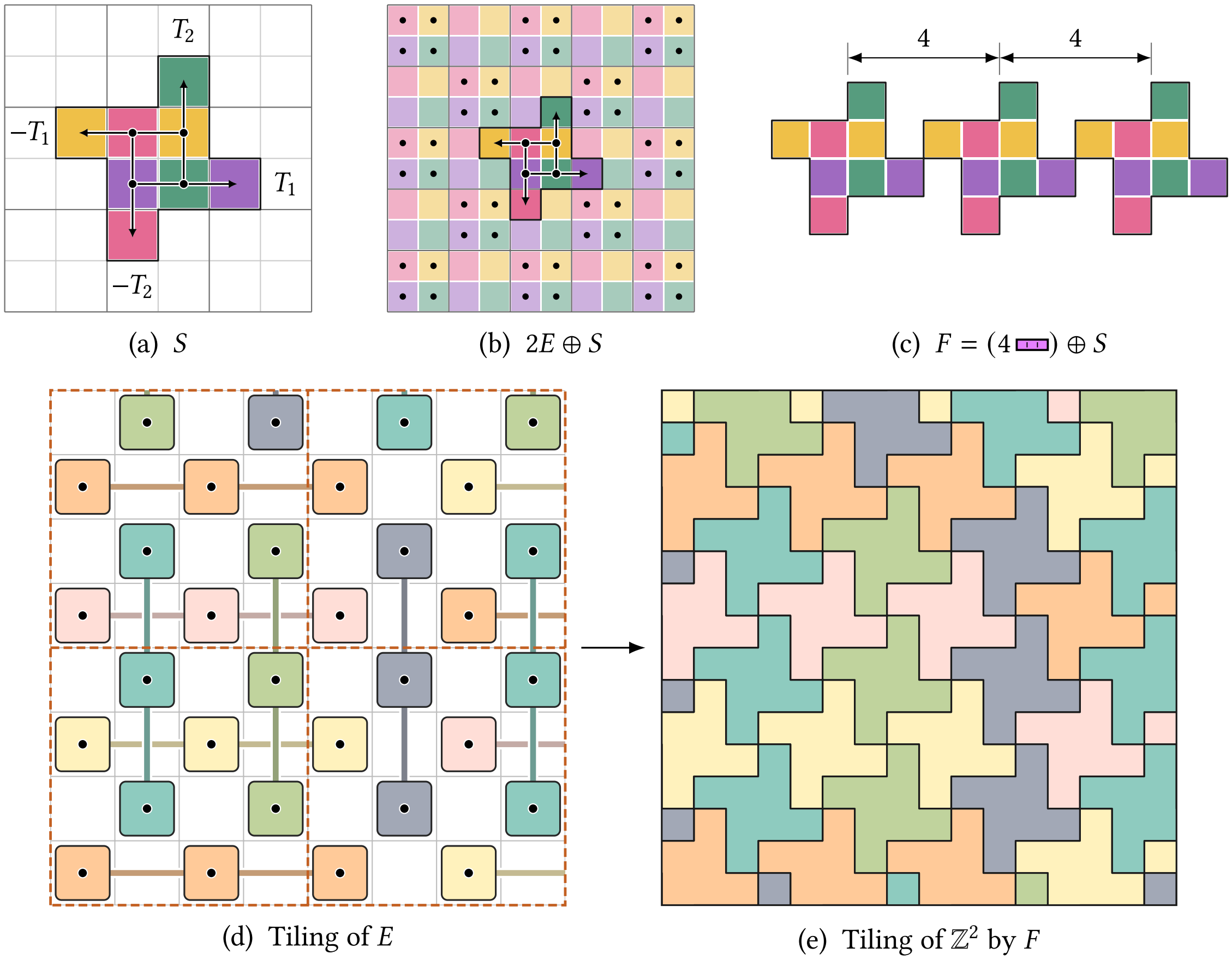
\begin{figure}[!htbp]
  \centering
  \begin{tikzpicture}[>=Latex,font=\small]
    \begin{scope}[x=0.62cm,y=0.62cm]
      \draw[black!20,thin] (-3,-3) grid[step=0.62cm] (3,3);
      \foreach \a in {-3,-1,1,3} {
        \draw[black!55,thin] (\a,-3) -- (\a,3) (-3,\a) -- (3,\a);
      }
      \pic at (0,0) {test cells};
      \pic at (0,0) {test outline};
      \pic at (0,0) {test arrows};
      \node at (2.5,-0.5) {$T_1$};
      \node at (0.5,2.5) {$T_2$};
      \node at (-2.5,0.5) {$-T_1$};
      \node at (-0.5,-2.5) {$-T_2$};
    \end{scope}
    \begin{scope}[shift={(4.64,0)},x=0.372cm,y=0.372cm]
      \begin{scope}
        \clip (-5,-5) rectangle (5,5);
        \foreach \x in {-6,-4,...,6} {
          \foreach \y in {-6,-4,...,6} {
            \pgfmathtruncatemacro{\blackblock}{mod(\x+\y+12,4)}
            \ifnum\blackblock=0
              \pic[opacity=0.52] at (\x,\y) {test cells};
              \foreach \i in {-0.5,0.5} {
                \foreach \j in {-0.5,0.5} {
                  \fill (\x+\i,\y+\j) circle (1.1pt);
                }
              }
            \fi
          }
        }
      \end{scope}
      \foreach \a in {-5,-3,...,5} {
        \draw[black!60,thin] (\a,-5) -- (\a,5) (-5,\a) -- (5,\a);
      }
      \pic at (0,0) {test cells};
      \pic at (0,0) {test outline};
      \pic at (0,0) {test arrows};
    \end{scope}
    \begin{scope}[shift={(10.2,0)},x=0.46cm,y=0.46cm]
      \foreach \x in {-4,0,4} {
        \pic at (\x,0) {test cells};
        \pic at (\x,0) {test outline};
        \draw[black!55,thin] (\x,2.2) -- (\x,3.05);
      }
      \foreach \x in {-4,0} {
        \draw[<->,thin] (\x,2.65) -- node[above] {$4$} (\x+4,2.65);
      }
    \end{scope}
    \node[below=3pt] at (0,-1.86) {(a)\enspace $S$};
    \node[below=3pt] at (4.64,-1.86) {(b)\enspace $2E\oplus S$};
    \node[below=3pt] at (10.2,-1.86) {(c)\enspace $F=(4\,\tromH)\oplus S$};
  \end{tikzpicture}
  \par\medskip
  \begin{tikzpicture}[x=0.39cm,y=0.39cm,>=Latex,font=\small]
    \definecolor{tile0}{HTML}{FFCA99}
    \definecolor{tile1}{HTML}{FFF2BD}
    \definecolor{tile2}{HTML}{FFDED7}
    \definecolor{tile3}{HTML}{8ECBBF}
    \definecolor{tile4}{HTML}{C0D39D}
    \definecolor{tile5}{HTML}{A2A8B6}
    \foreach \panel in {0,1} {
      \begin{scope}[shift={(\panel*19,0)}]
        \clip (0,0) rectangle (16,16);
        \ifnum\panel=0
          \draw[black!25,thin] (0,0) grid[step=0.78cm] (16,16);
        \fi
        \foreach \a/\b/\start/\first/\last in {1/0/1/0/4,0/1/3/-1/3} {
          \foreach \i in {\first,...,\last} {
            \foreach \j in {-1,0,1} {
              \pgfmathtruncatemacro{\shadeindex}{3*\b+mod(\i+\j+3,3)}
              \colorlet{groupcolor}{tile\shadeindex}
              \pgfmathtruncatemacro{\x}{\start+12*\a*\j+4*\b*\i}
              \pgfmathtruncatemacro{\y}{\start+12*\b*\j+4*\a*\i}
              \ifnum\panel=0
                \draw[groupcolor!77!black,line width=2pt,preaction={draw=white,line width=3.6pt}]
                  (\x,\y) -- ++(8*\a,8*\b);
              \fi
              \foreach \k in {0,4,8} {
                \begin{scope}[shift={(\x+\k*\a,\y+\k*\b)}]
                  \ifnum\panel=0
                    \draw[fill=groupcolor,draw=black!85,rounded corners=2pt,semithick]
                      (-0.84,-0.84) rectangle (0.84,0.84);
                    \draw[fill=black,draw=white,thin] (0,0) circle (1.65pt);
                  \else
                    \pic at (0,0) {test outline=groupcolor};
                  \fi
                \end{scope}
              }
            }
          }
        }
      \end{scope}
    }
    \draw[figorange!90!black,line width=0.9pt,dash pattern=on 3pt off 1.5pt]
      (0,0) rectangle (16,16) (0,8) -- (16,8) (8,0) -- (8,16);
    \draw[black!90,semithick] (19,0) rectangle (35,16);
    \draw[->,semithick] (16.5,8) -- (18.5,8);
    \node[below=3pt] at (8,0) {(d)\enspace Tiling of $E$};
    \node[below=3pt] at (27,0) {(e)\enspace Tiling of $\Z^2$ by $F$};
  \end{tikzpicture}
  \caption{(a) Packing the four dominoes of \cref{fig:simultaneous} into an octomino $S$.
    Each arrow joins a pair of the same color.  (b) The dotted blocks
    correspond to black squares.  (c) Three copies of $S$ form $F$.
    Each $2\,\tromH$ or $2\,\tromV$ in (d) has the same color as the
    corresponding copy of $F$ in (e).}%
  \label{fig:replace-points}
\end{figure}

\cref{fig:replace-points} illustrates the construction on our running example from
\cref{fig:simultaneous}.  We perform all four domino tests simultaneously by replacing
each cell of $\Z^2$ with a $2\times2$ block and dedicating each of the four
parity classes (the four corners of the block, corresponding to coordinate
parities modulo $2$) to a different test.  For $T_1$, we take the
lower-left cell of a block together with the lower-left cell of its right
neighbor.  Rotating this pair about the center of the first block
counterclockwise by $90^\circ$, $180^\circ$, and $270^\circ$ gives the pairs
for $T_2$, $-T_1$, and $-T_2$, respectively.  The union of these four pairs is
an octomino $S$ with quarter-turn symmetry (\cref{fig:replace-points}(a)).

In this example, to turn a solution $E_0\subseteq(\Z/4\Z)^2$ (with periodic
extension $E$) into a tiling of $\Z^2$ by a single prototile $F$, first
place a copy of $S$ at each point of $2E$ (\cref{fig:replace-points}(b)).  Because
all shifts in $2E$ are even in both coordinates, the four tests stay segregated
by parity: looking only at the lower-left cell of each $2\times2$ block
recovers the purple horizontal domino $T_1$ at each point of $E$, so the purple pairs
cover those cells exactly once because $E_0$ passes the test for $T_1$.
Similarly, because $E_0$ passes the tests for $T_2$, $-T_1$, and $-T_2$, the
other three colored pairs cover the other three corners of every block exactly
once; hence $2E\oplus S$ tiles $\Z^2$.  Finally, define
$F=(4\,\tromH)\oplus S$ (\cref{fig:replace-points}(c)): each $2\,\tromH$ in the tiling
of $E$ (\cref{fig:replace-points}(d)) groups three copies of $S$ spaced $4$ apart
into a copy of $F$, while each $2\,\tromV$ groups three copies of $S$ into a
quarter-turn of $F$.  Thus the tiling of $E$ by $2\,\tromH$ and $2\,\tromV$
yields a tiling of $\Z^2$ by $F$ (\cref{fig:replace-points}(e)).

More generally, for an arbitrary simultaneous tiling instance, we convert each
test tile $T\in\calT$ on the $M\times M$ torus into a $\Z^2$ test tile by
choosing one representative in $\Z^2$ for each point of $T$ (plus shifted
variants described below).  Generalizing the four parity classes ($2\times2$
blocks) of our running example, we choose a large even integer $m$ and
partition the $m^2$ residue classes of $\Z^2/m\Z^2$ among all these $\Z^2$
test tiles and their quarter-turns.  In each class, we place a copy of its
assigned tile scaled by $m$, arranged so that their union $S$ has quarter-turn
symmetry (possible because $\calT$ is closed under quarter-turns), with the
representatives within each $\Z^2$ test tile separated by more than $2d$ so
that three copies of $S$ spaced $md$ apart are disjoint.
As in the running example, any solution $E_0$ with periodic extension $E$
yields a tiling $mE\oplus S$ of $\Z^2$, and the $d\,\tromH$ and $d\,\tromV$
tiles in $E$ group these $S$ tiles into translated and quarter-turned copies of
the single centrally symmetric prototile $F=(md\,\tromH)\oplus S$.

To extract a simultaneous-tiling solution from an \emph{arbitrary} tiling of $\Z^2$
by lattice rigid motions of $F$, two challenges arise that did not appear in
our running example:
\begin{enumerate}
\item \textbf{Grid alignment:} Using a single residue class per test does not prevent
   copies of $F$ from shifting off the $m\Z^2$ grid.  We therefore assign
   \emph{several} residue classes to each $\Z^2$ test tile so that $S$ satisfies a
   local overlap condition (proved to exist probabilistically and found by
   exhaustive search).  This forces
   arbitrarily large regions of any tiling by $F$ to align on a common $m\Z^2$
   grid; passing to a limit
   yields an $m\Z^2$-aligned tiling, from which we
   read off a translation set $E\subseteq\Z^2$ passing every $\Z^2$ test tile
   and tiled by $d\,\tromH$ and $d\,\tromV$.
\item \textbf{$M$-periodicity:} Whereas the four domino tests of our running example
   automatically forced $E$ to be periodic, general $\Z^2$ test tiles
   need not force $E$ to repeat every $M$ rows and columns.  We therefore also
   include two variants of each $\Z^2$ test tile with a single point $v$
   shifted to $v+(M,0)$ or $v+(0,M)$.  Because the unshifted points of the
   $\Z^2$ test tile cover the same cells in all three variants, the cells left
   for the shifted point must match:
   $E+v=E+v+(M,0)=E+v+(0,M)$, forcing $E$ to be $M$-periodic (and defining
   $E_0=E\bmod M$).
\end{enumerate}

\subsection{Tiling the Euclidean Plane \label{sec:euclidean}}

\begin{lemma}[Four-key replacement]\label{lem:keys}
  Given a finite set $F\subset\Z^2$, we can compute a finite set
  $P\subset\Z^2$ such that the following are equivalent for any set
  $\mathcal M$ of Euclidean motions containing all real lattice rigid motions.%
\footnote{\protect\label{footnote:keys}%
    \leanlogo{} \leanstep{KeyReduction}{FourKey.correct} and
    \leanstep{Euclidean}{FourKey.euclidean} give the two equivalences.
    See \leanstep{FourKey}{FourKey.central} for symmetry and
    \leanstep{RealPeriodicity}{FourKey.recover_single_period_dense} and
    \leanstep{RealPeriodicity}{FourKey.double_period_of_single_period}
    for periodicity.}
  \begin{enumerate}
  \item $F$ tiles $\Z^2$ by lattice rigid motions.
  \item $P$ tiles $\Z^2$ by lattice isometries.
  \item The solid body of $P$ tiles $\R^2$ by motions in $\mathcal M$.
  \end{enumerate}

  \noindent
  If $F$ is centrally symmetric, then so is~$P$.
  A periodic tiling in (2) or (3) yields a tiling in (1) with two linearly
  independent periods.
\end{lemma}

\begin{figure}[!htbp]
  \centering
  \begin{tikzpicture}[scale=0.125]
    \fill[figpurple!20] (0,0) rectangle (30,30);
    \fill[white] (8,0) rectangle (9,5) (8,5) rectangle (12,8);
    \fill[white] (25,8) rectangle (30,9) (22,8) rectangle (25,12);
    \fill[white] (21,25) rectangle (22,30) (18,22) rectangle (22,25);
    \fill[white] (0,21) rectangle (5,22) (5,18) rectangle (8,22);
    \fill[figorange!30] (8,30) rectangle (9,35) (8,35) rectangle (12,38);
    \fill[figorange!30] (-5,8) rectangle (0,9) (-8,8) rectangle (-5,12);
    \fill[figorange!30] (21,-5) rectangle (22,0) (18,-8) rectangle (22,-5);
    \fill[figorange!30] (30,21) rectangle (35,22) (35,18) rectangle (38,22);
    \draw[black!15, line width=0.2pt] (-8,-8) grid[step=1] (38,38);
    \draw[figpurple!80!black, line width=0.7pt]
      (0,21) -- (0,0) -- (8,0) -- (8,8) -- (12,8) -- (12,5) -- (9,5) -- (9,0)
      -- (30,0) -- (30,8) -- (22,8) -- (22,12) -- (25,12) -- (25,9) -- (30,9)
      -- (30,30) -- (22,30) -- (22,22) -- (18,22) -- (18,25) -- (21,25) -- (21,30)
      -- (0,30) -- (0,22) -- (8,22) -- (8,18) -- (5,18) -- (5,21) -- cycle;
    \draw[figorange!85!black, line width=0.65pt]
      (8,30) -- (8,38) -- (12,38) -- (12,35) -- (9,35) -- (9,30);
    \draw[figorange!85!black, line width=0.65pt]
      (0,8) -- (-8,8) -- (-8,12) -- (-5,12) -- (-5,9) -- (0,9);
    \draw[figorange!85!black, line width=0.65pt]
      (22,0) -- (22,-8) -- (18,-8) -- (18,-5) -- (21,-5) -- (21,0);
    \draw[figorange!85!black, line width=0.65pt]
      (30,22) -- (38,22) -- (38,18) -- (35,18) -- (35,21) -- (30,21);

    \node[font=\footnotesize, text=figorange!85!black, above=2pt] at (10,38)
      {key};
    \node[font=\footnotesize, text=figpurple!85!black, below=2pt,
      fill=white, inner sep=1pt] at (10,0)
      {recess};
  \end{tikzpicture}
  \caption{The four-key tile $T$.  Translating the four white recesses
    of the $30\times30$ square to the opposite sides gives the four orange
    keys, forming a fundamental domain for $30\Z^2$.}%
  \label{fig:chiral-gadget}
\end{figure}
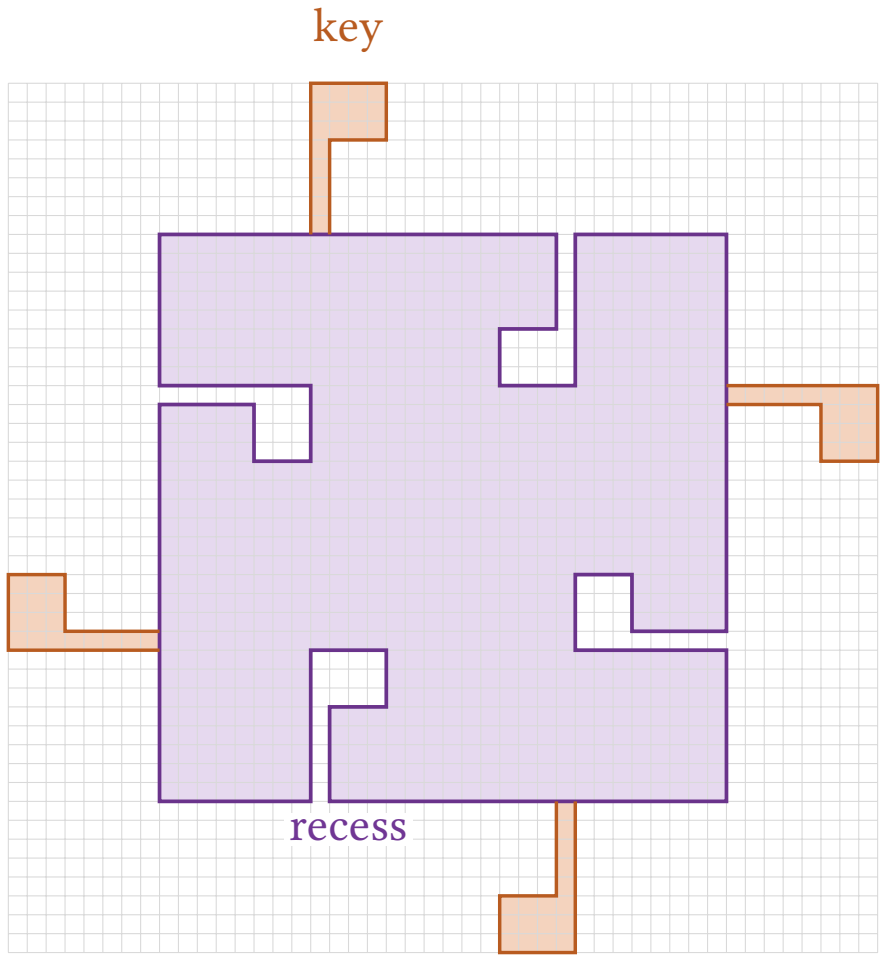

We adapt the 3D key-and-recess construction of Demaine and Langerman
\cite{DemaineLangerman2026} by setting $P=30F\oplus T$ (replacing each point
$e\in F$ by $30e+T$), where $T$ is the chiral four-key tile in
\cref{fig:chiral-gadget}.  Because $T$ has quarter-turn symmetry and tiles $\Z^2$ by
translations in $30\Z^2$, this replacement converts any tiling of $\Z^2$ by
$F$ via lattice rigid motions into a tiling by $P$ on $\Z^2$ and, by taking
solid bodies, on $\R^2$.

To recover a tiling of $\Z^2$ by $F$ from any tiling of $\R^2$ by the solid
body of $P$ under arbitrary Euclidean motions, we use that each asymmetric
recess of $T$ can be filled only by an unreflected key of an adjacent copy,
locking all copies
of $T$ onto a common rotated and translated $30\Z^2$ grid with the same
chirality.  Undoing this single global
isometry and scaling the grid down by $30$ recovers a tiling of $\Z^2$ by $F$
via lattice rigid motions.  In these grid coordinates, any nonzero period
of the original tiling becomes a nonzero integer period $v$ of the tiling by $F$.

On the cylinder $\Z^2/\Z v$, translate a band parallel to $v$ wider than twice
the diameter of $F$ by successive multiples of a lattice vector $w$ independent
of $v$.
The band has finitely many lattice points, each covered in finitely many
possible ways, so two disjoint bands have identical patterns of tiles.
Repeating the strip between their midlines gives a tiling of $\Z^2$ with
periods $v$ and a nonzero multiple of $w$
(analogous to \cite[Theorem~3.7.1]{GrunbaumShephard}, which assumes normal
and thus connected tiles).

\section{Hybrid Human/AI Paper \label{sec:ai}}

We made heavy use of AI to find, write, and formalize the proof,
and we do not claim that this paper is a complete human-readable account of it.
Instead, this paper (\protect\href{https://github.com/slef/one-tile-paper/blob/main/paper.texlish}{\texttt{paper.texlish}})
is the \emph{human half} of a hybrid human/AI
paper, containing only the part intended for humans:
an explanation of the problem and its history (\cref{sec:intro}),
the precise formalization of the theorem statements (\cref{sec:lean}),
and the main intuition behind the reduction (\cref{sec:overview}).
The rigor of the proof comes from the Lean~4 formalization (in
\protect\href{https://github.com/slef/one-tile-paper}{the repository} \cite{OneTileRepo}) rather than
from the text.

The companion \emph{AI half} (\protect\href{https://slef.github.io/one-tile-paper/slop.pdf}{\texttt{slop.pdf}},
source \protect\href{https://github.com/slef/one-tile-paper/blob/main/slop.texlish}{\texttt{slop.texlish}})
is an LLM-generated
technical article, not meant for human consumption, which gives the full
details of the construction and both directions of the proof, together with a
description of the finite algebraic verification program
\protect\href{https://github.com/slef/one-tile-paper/blob/main/check-rotation.cpp}{\texttt{check-{}rotation.cpp}}
(which checks the sign-symmetric clock bijections and selected fibers of the
forward position tests in all four orientations).

\section*{Acknowledgments}

We thank the MIT CompGeom Group for helpful discussions
and for providing an inspiring atmosphere.
We used \protect\href{https://texlish.org/}{Texlish} \cite{Texlish} to typeset this paper
and \protect\href{https://github.com/slef/leanquote}{leanquote} \cite{leanquote} to include
the Lean statements directly from the source files.
We used the following LLM models: GPT 6.3 Astra and Gemini Neon.
\leanquotetrademark

\AddToHook
   {cmd/thebibliography/after}%
   {\setlength\itemsep{0pt}%
    \setlength\parskip{0pt}}%

\bibliographystyle{alpha-key}%
\bibliography{paper}%

\end{document}